\documentclass[]{aa}  
\usepackage{ae,aecompl}
\usepackage{adjustbox}
\usepackage{placeins}
\usepackage{graphicx}
\usepackage{txfonts}
\usepackage{hyperref}
\usepackage{xcolor}

\usepackage{orcidlink}

\hypersetup{colorlinks,linkcolor={blue},citecolor={blue},urlcolor={blue}}  
\usepackage{epsf,palatino,url,wrapfig,array,setspace,amsmath,amssymb,fancyhdr,multirow,lscape,appendix,rotating}
\usepackage{graphicx, graphics,epsfig,txfonts}
\usepackage{threeparttable}
 \usepackage{cancel}
\newcommand{\lB}{\ell_{\rm B}}
\newcommand{\sth}{\sigma_{\rm T}}
\newcommand{\thr}{\sigma_{\rm thr}}
\newcommand{\frec}{f_{\rm rec}}
\newcommand{\nsec}{n_{\rm sec}}
\newcommand{\nprim}{n_{\rm prim}}
\newcommand{\nph}{n_{\gamma}}
\newcommand{\scr}{\sigma_{0,\rm c}}
\newcommand{\ml}{\mathcal{L}}
\newcommand{\mb}{\mathcal{B}}
\newcommand{\syn}{\mathcal{R}_{\rm syn}}
\newcommand{\rad}{\Gamma_{\rm rad}}
\begin{document}

\title{A dynamical-system approach to relativistic magnetic reconnection with pair production}
   \titlerunning{Pair production feedback in magnetic reconnection}
   \author{K. X. Argyropoulos\orcidlink{0009-0009-9162-4911}\inst{1}\thanks{\email{xanthos.argyropoulos@kuleuven.be}}, and M.~Petropoulou\orcidlink{0000-0001-6640-0179}\inst{2,3}, and
   F.~Bacchini\orcidlink{0000-0002-7526-8154}\inst{1,4}}  
   \institute{Centre for mathematical Plasma Astrophysics, Department of Mathematics, KU Leuven, Leuven, Belgium
\and
   Department of Physics, National and Kapodistrian University of Athens, University Campus Zografos, GR~15784, Athens, Greece
\and
    Institute of Accelerating Systems \& Applications, University Campus Zografos, Athens, Greece  
\and
   Royal Belgian Institute for Space Aeronomy, Solar-Terrestrial Centre of Excellence, Brussels, Belgium
   }
   \date{Received ... ; accepted ...}
  \abstract
   {Photon--photon pair production in relativistic magnetic reconnection can enrich the plasma with secondary pairs and regulate its magnetization. While previous studies have provided valuable insight into this self-regulation, a more complete characterization of equilibrium stability remains an open problem.}
   {We investigate the coupled dynamics of pairs and photons in relativistic magnetic reconnection analytically, derive equilibrium solutions, investigate their stability, and determine the maximal attainable pair multiplicity.}
   {We develop a simplified model describing the evolution of primary pairs, synchrotron photons, and secondary pairs produced through photon--photon interactions. The resulting system of coupled ordinary differential equations is studied analytically and solved numerically.}
   {We identify three equilibrium magnetizations: two supra-threshold solutions, $\sigma_\mp$, and one near-threshold solution, $\thr$. The former solutions exist only when the initial magnetization satisfies $\sigma_0>\scr$, where $\scr$ is a critical magnetization. Linear stability analysis shows that $\sigma_+$ and $\thr$ are stable, whereas $\sigma_-$ is a saddle point. Numerical integration shows that the system consistently evolves toward $\sigma_+$ whenever this solution exists, while systems with $\sigma_0<\scr$ evolve toward $\thr$. This analysis allows us to determine the maximal pair multiplicity supported by the system.}
   {Within the framework of our simplified model, pair--photon feedback can lead to qualitatively different equilibrium states depending on the initial magnetization of the system, leading either to a weakly pair-enriched supra-threshold state or to a near-threshold state with enhanced pair loading.}  
   \keywords{}
   \maketitle
%
%-------------------------------------------------------------------

\section{Introduction}
\label{sec:intro}
Magnetic reconnection is a physical process that occurs in plasmas when antiparallel magnetic field lines break and reconnect across a thin current sheet also known as the reconnection layer. The tearing and reconnection of magnetic field lines releases magnetic energy that is converted into plasma heating and bulk acceleration as well as nonthermal particle acceleration \citep[see e.g.,][for recent reviews]{2022NatRP...4..263J, SUG2025}. A central parameter in the study of reconnection is the magnetization $\sigma_0=2u_B/h$, where $u_{\rm B}=B^2/(8\pi)$ is the magnetic energy density, $B$ is the magnetic field strength in the upstream region of the reconnection layer, and $h$ is the plasma enthalpy density. This parameter essentially encodes how much magnetic energy is available to transfer to the plasma. 

Magnetic reconnection is classified as \emph{relativistic} when $\sigma_0\gg1$. In this regime, the Alfv\'en speed approaches the speed of light, greatly increasing the rate of reconnection, $\beta_{\rm rec}$, which is dictated by the inflow speed, $v_{in}/c\sim 0.1$. The abundance of magnetic energy creates an environment efficient for nonthermal particle acceleration, making relativistic reconnection appealing for the explanation of high-energy electromagnetic signals from a plethora of astrophysical sources, such as pulsar magnetospheres \citep[e.g.,][]{Lyubarskii1996, Hakobyan2019}, pulsar wind nebulae \citep[][]{SS2011,Cerutti2020}, magnetospheric regions of accreting black holes \citep[e.g.,][]{Beloborodov2017,SB2020, Sridhar2021, Mehlhaff2021}, and relativistic jets \citep[see, e.g.,][]{Petropoulou2016, Medina2023, Stathopoulos_2026}.

Collisionless relativistic reconnection has been extensively studied in recent years through first-principles particle-in-cell (PIC) simulations \citep[e.g.,][]{Cerutti2012, SS2014}. These studies show that, for the case of pair plasmas, electron--positron pairs are effectively accelerated to a power-law distribution with index $p$, approaching unity as $\sigma_0 \gg 1$, and with a Lorentz-factor cutoff $\Gamma_{\rm max}$ that depends on the magnetization parameter \citep[see, e.g.,][]{2014PhRvL.113o5005G, SS2014, Werner18}. High-energy photons are then produced through synchrotron radiation and/or inverse Compton scattering. These energetic photons may further interact with low-energy photons to generate secondary pairs via photon--photon pair production processes \citep{Jauch_Rohrlich1976}. Such pair enrichment has the potential to alter the composition of the plasma and thereby its effective magnetization. The impact of pair production on plasma magnetization has recently been studied with PIC simulations \citep{Hakobyan2019,Mehlhaff2021, Hakobyan2023} as well as through analytical approaches \citep{Chen2023, SPSG2024}.

In particular, \cite{Chen2023} focused on pair production from synchrotron photons in relativistic magnetic reconnection. They examined how secondary pairs modify the magnetization in the strong synchrotron cooling regime and used analytical methods to search for equilibrium states. They found that the system can reach a self-regulated stable equilibrium with a magnetization lower than the initial value, scaling with the upstream magnetic field as $\sigma_{\pm}\propto B^{-1/2}$. They also identified a second equilibrium solution with much higher magnetization, but argued that it was unstable. Their results were applied to specific astrophysical scenarios, demonstrating the role of pair production in setting the otherwise unknown plasma magnetization in these environments. While this study provides valuable insight into the self-regulation of magnetization by pair production, a more complete characterization of equilibrium stability remains an open problem.

In this paper, we build on the work of \citet{Chen2023} by investigating  the coupled dynamics of pairs and photons in relativistic reconnection. 
To this end, we develop a mathematical framework based on a simplified set of equations governing the evolution of the pair and photon distribution functions. Although reconnection layers are inherently complex and inhomogeneous systems \citep[e.g.,][]{Hakobyan2019}, our aim is to construct a reduced description that captures the essential physical processes governing pair creation and photon evolution while retaining sufficient simplicity to allow for an analytical treatment providing physical insights.  
Similar approaches have been employed in high-energy astrophysics to investigate the coupled evolution of particle populations and radiation fields using simplified kinetic equations (e.g., \citealt{PM12, Petropoulou2014}) and reduced dynamical models (e.g., \citealt{Mastichiadis2022}). Following this general approach, we focus on deriving equilibrium solutions, investigating their stability through linear perturbation analysis, and determining the maximum attainable pair multiplicity as a function of three key physical parameters: the upstream magnetic field strength $B$, the current sheet size $L$, and the initial magnetization $\sigma_0$. 

This paper is structured as follows. In Section~\ref{sec:Analytic_Model} we introduce the physical model and derive the equations describing the dynamics of pair--photon coupling. Section~\ref{sec:Dynamical_System_Analysis} addresses the equilibrium points of the system and classifies their stability. In Section~\ref{sec:Numerical_Results} we set up a numerical integration of the characteristic differential equations and present the respective solutions. Finally, in Section~\ref{sec:Discussion_and_Conclusions} we discuss the physical implications of our findings and compare with previous studies, and we summarize our conclusions.

\section{Analytic Model}
\label{sec:Analytic_Model}

\subsection{General description}
We consider a current sheet with an area $L^2$ and thickness $\beta_{\rm rec} L$, fed with pairs originating from the cold upstream plasma with magnetization $\sigma_0 \gg1$. These primary pairs are then accelerated, e.g., at reconnection X-points, into a power-law energy distribution $f(\Gamma) \propto\Gamma^{-p}$, with the spectral index $p$ depending on the upstream magnetization and with the typical Lorentz factor $\Gamma$ being proportional to it (see, e.g., \citealt{2001ApJ...562L..63Z, 2003ApJ...586...72L, 2008ApJ...682.1436L, Werner18, Uzdensky_2022}). 

Due to the presence of magnetic fields, pairs start cooling by synchrotron radiation\footnote{We neglect inverse Compton scattering assuming that is subdominant with respect to synchrotron energy losses.}, emitting photons at energies $\epsilon_\gamma \approx b \Gamma^2$ (in units of $m_e c^2$), where $b = B/B_{\rm cr}$ is a dimensionless magnetic field and $B_{\rm cr} = m_e^2 c^3/ (\hbar e) \simeq 4.4 \times 10^{13}$~G is the critical magnetic field above which quantum electrodynamic effects become important. The produced $\gamma$-ray photons may be susceptible to attenuation by lower energy synchrotron photons due to photon--photon pair creation. Secondary pairs created in the volume $V = \beta_{\rm rec} L^3$ are carried along the outflow, enriching the surrounding medium. Such enrichment can lower the upstream magnetization, thus steepening the distribution of accelerated pairs, and reducing the typical energy of nonthermal particles. At some point the accelerated pairs will not be energetic enough to produce photons capable of pair creation, possibly driving the system to an equilibrium state. 

\subsection{Mathematical description}
In the problem under study, the three relevant particle species are primary pairs (``prim''), $\gamma$-ray photons (``$\gamma$''), and secondary pairs (``sec''). To analytically track the problem, we approximate each particle population as monoenergetic, representing its extended distribution function by a Dirac delta centered at a characteristic energy, $f(\epsilon) = f_0 \delta(\epsilon - \epsilon_*)$. This is a good approximation when the particle and photon distributions are hard, like in our case, so that most of the energy is carried by particles with energy $\epsilon_*$.

Under this working hypothesis, the kinetic equations governing the temporal evolution of the three species can be simplified to a system of coupled ordinary differential equations (ODEs; see \citealp{SK07} and \citealp{PM12}, for similar problems addressed with the same approach). These equations are written in terms of normalized number densities $n_{i}=\epsilon_{i} \Tilde{n}_{i}(\epsilon_{i}) \sth L$, where $\epsilon_{i}$ is the energy (normalized to the electron rest mass energy $m_{\rm e} c^2$) of particle species $i$, and $\Tilde{n}_{i}(\epsilon_{i})$ is the differential number density. We normalize time in units of the plasma advection timescale from the current sheet, $\tau = t/t_{\rm adv}\approx ct/L$. We also express the magnetic energy density $u_{\rm B}$ in terms of the magnetic compactness, $\lB$, which is defined as $\lB=u_{\rm B} \sth L /(m_{\rm e} c^2)$~\citep[e.g.][]{PM11, Beloborodov2017, Chen2023}. 

The magnetization near the reconnection layer, assuming the upstream plasma is cold, can be written as
\begin{equation}
    \sigma =\frac{B^2 \sth L}{4\pi m_{\rm e} c^2 (n_0 + \nsec)} = \frac{\sigma_0}{1+\eta},
    \label{eq:sigma}
\end{equation}
where $\eta = \nsec/n_0$ describes the enrichment of plasma with secondary pairs \citep{Hakobyan2019} and  
\begin{equation}
\sigma_0=\frac{2 u_{\rm B}  \sth L}{m_{\rm e} c^2 n_0}=\frac{2 \lB}{n_0}
\label{eq:sigma0}
\end{equation}
is the plasma magnetization in the absence of pair enrichment. 

Primary pairs are injected into the system at a rate $Q_{\rm inj}^{\rm prim} = Q_0 \, \delta(\Gamma-\kappa \sigma)$ where $\kappa \sim 3$--$4$ \citep[see e.g.][and references therein]{Chen2023} and $Q_0=4 \frec \lB/(\kappa \sigma)$; this is obtained by equating the injected energy flux, entering from both sides of the current sheet, to relativistic primary pairs with a fraction $\frec$ of the Poynting flux $S_{\rm P} = c E_{\rm rec} B/(4 \pi) = c\beta_{\rm rec} B^2 / (4 \pi)$. Pairs lose energy due to synchrotron losses. In our framework, radiative losses are described by a catastrophic loss term, $L_{\rm syn}= \nprim \tau^{-1}_{\rm syn}$ where $\tau_{\rm syn}^{-1}=(4/3)\lB \kappa \sigma$ \citep{SK07}. Moreover, pairs are escaping the system on the advection timescale, $\tau_{\rm esc} = 1$. This assumption is motivated by simulations showing that, in two dimensional settings, particles can remain trapped within plasmoids and are subsequently advected along the reconnection layer. 
We are interested in cases where synchrotron radiative losses are faster than particle escape, namely $\tau^{-1}_{\rm syn}\gg1$. In this fast-cooling regime, primary pairs produce plenty of photons before they escape, feeding the generation of secondary pairs.
With this assumption, the pairs cool down to $\gamma \gtrsim 1$ before escaping the system, allowing us to neglect their escape term. Then, the equation of the primaries can be written as
\begin{equation}
    \frac{{\rm d} \nprim}{\rm {d}\tau} = \frac{4 \frec \lB}{\kappa \sigma} - \frac{4}{3}\lB \kappa \sigma\,\nprim.
    \label{eq:prim}
\end{equation}

Synchrotron photons emitted by primary pairs are produced at a rate $Q_{\rm syn}$ and with energy $\epsilon_\gamma = b(\kappa \sigma)^2$. By equating the energy lost due to synchrotron radiation by pairs to the energy transferred to photons, the photon production term reads $Q_{\rm syn}=(4/3) \lB b^{-1}n_{\rm prim}$. 
Photons escape from the system on a timescale $\tau_{\gamma, \rm esc} = 1$. If these photons are energetic enough, they can pair produce on photons of energy $\epsilon_{\rm s} = 2 / \epsilon_\gamma$ (assuming that photon--photon pair creation occurs at the threshold limit $\epsilon_\gamma \epsilon_s=2$). These soft photons, which are also produced by the primary pairs, will be handled as a ``ghost'' particle population, since our approach does not allow for the description of extended particle distributions. Nevertheless, we can relate their number density to that of $\gamma$-rays assuming that they are part of the same power law, $n_s=\nph(\epsilon_s/\epsilon_\gamma)^{1-S}$, where $S$ is the photon index of the synchrotron spectrum. This photon index can be related to the spectral index of the parent particles. In an environment with $\sigma\gg1$, the spectral index of the accelerated particles approaches $p\to1$ \citep[e.g.,][]{2001ApJ...562L..63Z, 2008ApJ...682.1436L, 2014PhRvL.113o5005G, 2016ApJ...816L...8W}, the produced photon spectrum will also be a power-law with an index $(p+1)/2=1$. In a fast cooling regime, which is the focus of this work, the photon spectrum is steeper with an index $S=p/2+1=3/2$.

Pair creation comes to a halt if the energy of the $\gamma$-ray photons drops below a threshold. By requiring $\epsilon_s<\epsilon_\gamma$ and using the energy threshold condition for pair creation, $\epsilon_s=2/\epsilon_{\gamma}$, we find the threshold condition for $\gamma$-ray photons to be $\epsilon_\gamma>\sqrt{2}$. The latter translates into a lower limit on $\sigma$, which we define as the threshold magnetization,
\begin{equation}
    \thr\equiv 2^{1/4}\kappa^{-1}b^{-1/2}.
    \label{eq:sigma_thr}
\end{equation}
The rate at which $\gamma$-ray photons are lost due to photon--photon pair production can be written as $L_{\gamma\gamma}=(1/3) \nph n_{s} \mathcal{H}(\epsilon_\gamma-\sqrt{2})$ or equivalently $L_{\gamma\gamma}= (1/3) n_{\gamma}^2 (2/\epsilon_\gamma^2)^{1-S}\mathcal{H}(\epsilon_\gamma-\sqrt{2})$; here, $\mathcal{H}(x)$ denotes the Heaviside function. The equation for the $\gamma$-ray synchrotron photons then reads
\begin{equation}
    \frac{{\rm d} \nph}{{\rm d}\tau} = \frac{4}{3}\lB b^{-1}\nprim - \nph - \frac{1}{3}\left(\frac{\sigma}{\thr}\right)^{a}\nph^2 \mathcal{H}\left(\sigma-\thr\right),
\end{equation}
where $a=4(S-1)$.

By equating the energy loss rate of $\gamma$-ray photons with the energy gain of secondary pairs due to photon--photon pair production, the production rate of secondary pairs reads $Q_{\gamma\gamma}^{\rm sec}=(2/3) \, \nph^2 (2/\epsilon_\gamma^2)^{1-S}\mathcal{H}(\sigma - \thr)$. We assume that secondary pairs, upon their production, share the energy of the $\gamma$-ray photon, which is a good approximation for interactions occurring close to the threshold. We do not account for the synchrotron cooling of these pairs, since we are only interested in their contribution to the ambient pair density, which regulates the magnetization. This does not result in any loss of relevant information, as we only track the number density of these pairs, rather than their energy distribution. The equation for the secondaries therefore reads
\begin{equation}
    \frac{{\rm d} \nsec}{{\rm d}\tau} =\frac{2}{3}\left(\frac{\sigma}{\thr}\right)^{a}\nph^2\mathcal{H}\left(\sigma - \thr \right) - \nsec.
\end{equation}

We close this section by summarizing the set of equations describing the pair--photon coupling and regulation of the plasma magnetization:
\begin{align} 
\label{eq:ODEs1}
    &\frac{{\rm d} \nprim}{{\rm d}\tau}=\frac{4 \frec \lB}{\kappa \sigma(\tau)} -\frac{4}{3}\lB\kappa\sigma(\tau)\nprim(\tau),  \\ 
    \label{eq:ODEs2}
    &\frac{{\rm d}\nph}{{\rm d}\tau}= \frac{4\lB}{3 b} \nprim(\tau)-\nph(\tau)-\frac{1}{3}\left(\frac{\sigma(\tau)}{\thr}\right)^{a}\nph^2(\tau)\mathcal{H}\left(\sigma(\tau)-\thr\right),  \\     
    \label{eq:ODEs3}
    &\frac{{\rm d}\nsec}{{\rm d}\tau}=\frac{2}{3}\left(\frac{\sigma(\tau)}{\thr}\right)^{a} \nph^2(\tau)\mathcal{H}\left(\sigma(\tau)-\thr\right)-\nsec(\tau), \\ 
    \label{eq:ODEs4}
    &\sigma(\tau)=\frac{\sigma_0}{1+\nsec(\tau)/n_0}.
\end{align}
Our physical problem is a type of Filippov dynamical system, as it has a discontinuous derivative that defines a switching surface at $\sigma(\tau) = \thr$ \citep[e.g.][]{diBernardo}.

\section{Dynamical System Analysis} \label{sec:Dynamical_System_Analysis}
In this section, we derive equilibrium solutions of the pair--photon dynamical system and study their stability through a linear perturbation analysis. We will employ $\frec=0.5$, $\kappa=4$, $S=3/2$ (or equivalently $a=2$). The Heaviside function has been replaced with a smoothed hyperbolic tangent profile, making the problem more tractable from both analytical and numerical perspectives,
\begin{equation} \label{eq:beta_sigma}
    \beta(\sigma)=\frac{1}{2}+\frac{1}{2}\tanh{\left(q\left(\frac{\sigma}{\thr}-1\right)\right)},
\end{equation}
where $q$ regulates the steepness of the profile.

\subsection{Stationary Solutions}
Equilibrium in the dynamical system of Eqs.~\eqref{eq:ODEs1}--\eqref{eq:ODEs4} is attained in two possible ways: (i) the initial magnetization decreases to a level where pair production ceases, or (ii) the rate of secondary pair production balances with the escape rate, thus keeping the initial magnetization constant.

Equilibrium solutions, indicated with barred symbols, can be obtained by setting the time derivatives of Eqs.~\eqref{eq:ODEs1}--\eqref{eq:ODEs3} to zero. The trivial stationary solution of the dynamical system of equations is obtained in the absence of pair creation, namely for $\sigma_0<\thr$ (\textit{sub-threshold}). In this case, $\beta=0$ and so the system is described by $\bar{n}_{\rm sec}=0$, $\bar{\sigma}=\sigma_0$, $\bar{n}_{\rm prim}=3\frec/(\kappa \sigma_0)^2$ and $\bar{n}_\gamma=(4/3)\lB b^{-1}\bar{n}_{\rm prim}$. 

If $\sigma_0 > \thr$, secondary pairs are produced. Depending on the values of the upstream magnetic strength $B$, the far upstream magnetization $\sigma_0$, and the size of the layer $L$, secondary pairs may regulate the magnetization near the reconnection layer. As a result, the system may settle at $\thr$, $\sigma_0$, or somewhere in between. We  distinguish two scenarios. First, we look at stationary solutions that are far above $\thr$ (\textit{supra-threshold}), allowing us to practically set $\beta=1$. Then, we investigate stationary solutions near the threshold (\textit{near-threshold}). In the latter case, the treatment of $\beta$ becomes more complicated.

\subsubsection{Supra-threshold equilibrium}
Starting with the first case, the system at an equilibrium state satisfies the following four equations,
\begin{align} 
\label{eq:n_pr_G}
    &\bar{n}_{\rm prim}=\frac{3 \frec}{\left(\kappa \bar\sigma\right)^2}, \\ \label{eq:n_gamma_G}
    &\bar{n}_{\gamma}^2+ 3 \left(\frac{\thr}{\bar\sigma}\right)^2\bar{n}_{\gamma}- 4 \left(\frac{\thr}{\bar\sigma}\right)^2\lB b^{-1} \bar{n}_{\rm prim}=0,\\ 
    \label{eq:n_sec_G}
    &\bar{n}_{\rm sec}=\frac{2}{3}\left(\frac{\bar\sigma}{\thr}\right)^2\bar{n}_{\gamma}^2, \\ \label{eq:sigma_G}
    &\bar{n}_{\rm sec}=2\lB\left(\frac{1}{\bar\sigma}-\frac{1}{\sigma_0}\right).
\end{align}
Solving Eq.~\eqref{eq:n_gamma_G} for the positive root and substituting Eq.~\eqref{eq:n_pr_G} yields
\begin{equation}
    \bar{n}_{\gamma}=\frac{3}{2}\left( \frac{\thr}{\bar\sigma}\right)^2\left(\sqrt{1+\frac{16}{3}\frac{\frec\lB}{b\kappa^2\thr^2}}-1\right).
\end{equation}
Combining Eqs.~\eqref{eq:n_sec_G} and \eqref{eq:sigma_G} we can write
\begin{equation}
    \bar{n}_{\gamma}=\sqrt{\frac{3}{2}\left( \frac{\thr}{\bar\sigma}\right)^2\bar{n}_{\rm sec}}=\sqrt{3 \lB \left( \frac{\thr}{\bar\sigma}\right)^2\left(\frac{1}{\bar\sigma}-\frac{1}{\sigma_0}\right)}.
\end{equation}
Finally, by equating the last two expressions for $\bar{n}_\gamma$ we obtain an equation for $\bar\sigma$ in the form $g(x;\sigma_0,\mb,\ml)=0$,
\begin{align}
\sqrt{1+A_1 \mb^{2}\ml}-\sqrt{A_2\mb^{3}\ml x^{2}\left(\frac{1}{x}-\frac{1}{\sigma_0}\right)}-1=0,
    \label{eq:root}
\end{align}
where $\mb = B/B_*$ and $\ml = L/L_*$ are dimensionless variables. We set $B_* = 1~\rm kG$ and $L_* = 10^{12}~\rm cm$ (corresponding to $L \sim 5 \, R_g$ for a gravitational radius of a black hole with mass $M\sim 1.5 \times 10^6 \, M_\odot$, where $R_{\rm g}= G M/c^2$).

The magnetic compactness, the dimensionless magnetic field $b$, and threshold magnetization are written in terms of $\mb, \ml$ as
\begin{align}
    &\lB = \ell_* \mb^2\ml \simeq 3.2\times10^{-2} \, \mb^2\ml ,\\
    &b =  b_*\mb \simeq  2.3\times10^{-11} \, \mb , \\
    &\thr = \sigma_{\rm thr*} \mb^{-1/2} \simeq 6.2\times10^4 \, \mb^{-1/2}.
\end{align}
The coefficients appearing in Eq.~\eqref{eq:root} are
\begin{align}
    & A_1=\frac{16}{3}\frec \ell_{*}b^{-1}_* \kappa^{-2} \sigma_{\rm thr*}^{-2} \simeq 0.06, \\
    & A_2=\frac{4}{3}\ell_{*} \sigma_{\rm thr*}^{-2} \simeq 10^{-11}.
\end{align}
Eq. ~\eqref{eq:root} can be transformed into a quadratic equation:
\begin{equation}
\label{eq:quadratic_equation}
    \left(\frac{x}{\sigma_0}\right)^2-\frac{x}{\sigma_0}+\frac{1}{4}\frac{\scr}{\sigma_{0}}=0,
\end{equation}
which can have up to two real roots
\begin{equation} 
    \sigma_{\mp}=\frac{\sigma_0}{2}\left(1\mp \sqrt{1-\frac{\scr}{\sigma_0}}\right).
    \label{eq:sigma_mp}
\end{equation}
as long as $\sigma_0 > \scr$. The two real roots coalesce to the value of $\scr/2$ at $\sigma_0 = \scr$, while they cease to exist for $\sigma_0<\scr$ (both roots become imaginary). In this case, Eqs.~\eqref{eq:ODEs1}--\eqref{eq:ODEs4} no longer support solutions in the supra-threshold regime ($\beta=1$). 

The critical initial magnetization, $\scr$, that appears in our analysis is defined as
\begin{eqnarray}
    \scr&=&\frac{4}{A_2\mb^3\ml}\left(\sqrt{1+A_1\mb^2\ml}-1\right)^2 \nonumber \\ &\approx& 4\times10^{11}\mb^{-3}\ml^{-1}\left(\sqrt{1+0.06\mb^2\ml}-1\right)^2.  
    \label{eq:sigma0_c}   
\end{eqnarray}

\begin{figure*}
\centering
\includegraphics[width = 0.85\textwidth]{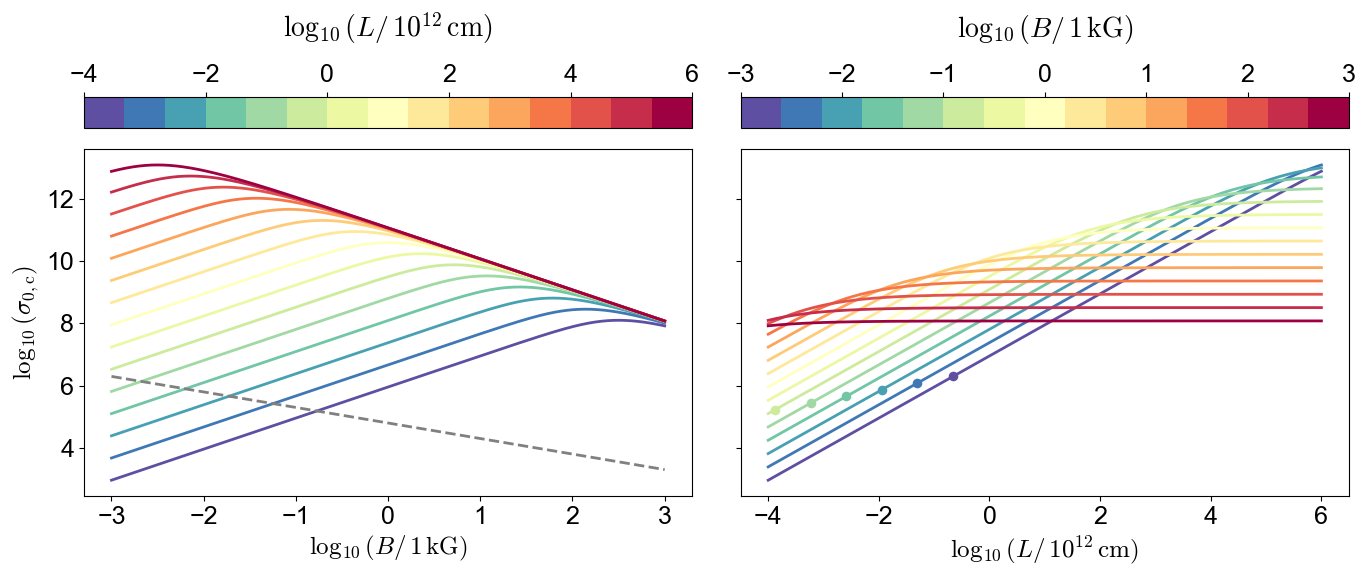}
\caption{Graphical representation of the critical magnetization $\scr$ dependence on $\mb$ and $\ml$. \textit{Left panel:} Dependence on the magnetic field strength for different $\ml$ values. \textit{Right panel:} Dependence on the size of the current sheet length for a range of $\mb$ values. For comparison, the threshold magnetization is indicated with a gray line (left panel) and colored markers (right panel).}
\label{fig:critical_magnetization}
\end{figure*}

The dependence of the critical magnetization on the system parameters is displayed in Figure~\ref{fig:critical_magnetization}. 
The initial plasma magnetization must exceed the critical value $\scr$ indicated by each colored line, to ensure the existence of physical solutions in this regime. The combination of weak magnetic fields ($B<100$~G) and large layers ($L>10^{15}$~cm) leads to extremely high values of $\scr$, thus making less likely the realization of supra-threshold equilibrium solutions in relevant astrophysical systems. 

\begin{figure*}
    \centering
    \includegraphics[width=0.85\linewidth]{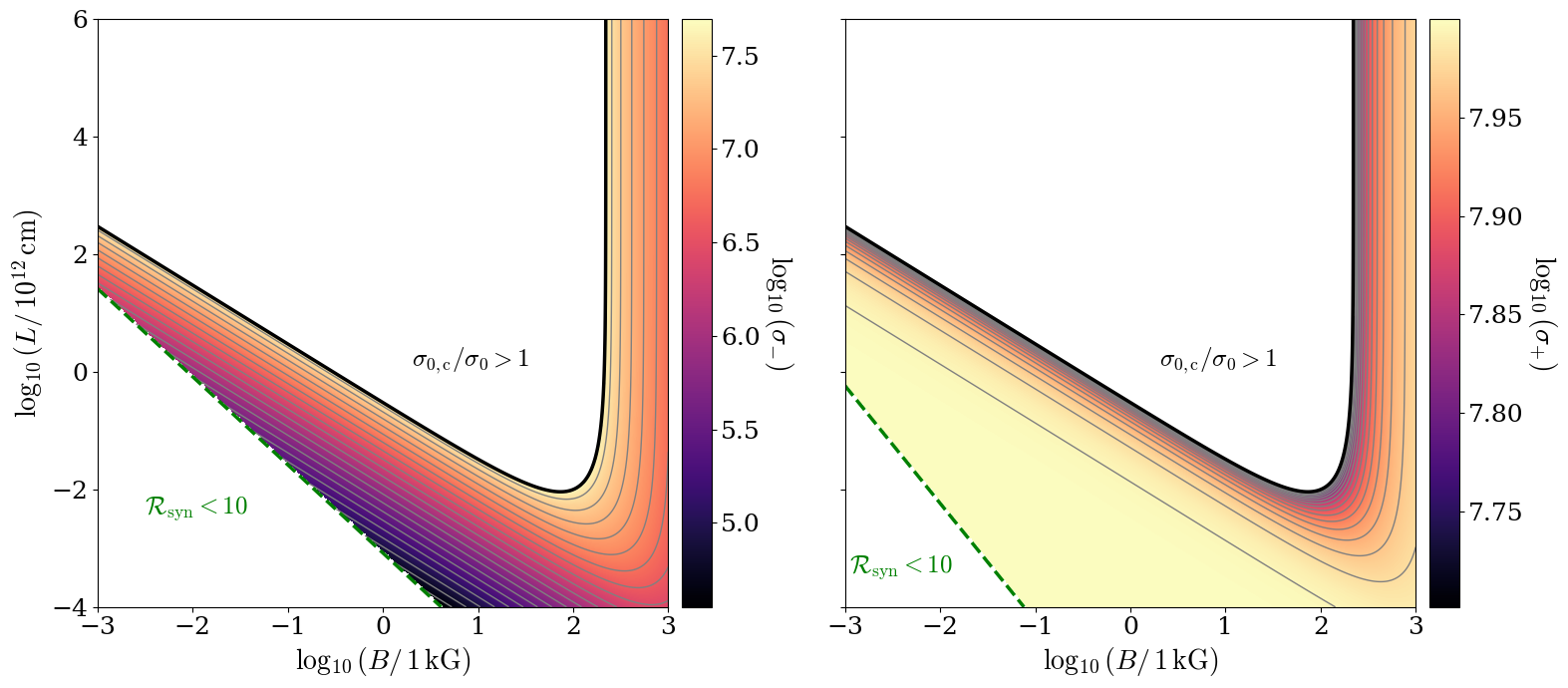} 
    \caption{ The $\ml$--$\mb$ parametric space of the lower (left) and higher (right) equilibrium solutions $\sigma_-$ and $\sigma_+$, with an initial magnetization $\sigma_0=10^8$. Regions where synchrotron cooling is inefficient have been left out of the study. Both equilibrium points vanish when $\scr/\sigma_0>1$. The dashed green line at the bottom left corner corresponds to $\syn=10$, an arbitrary limit below which synchrotron cooling stops dominating over the escape term. The solid black line defines the limit-solution where the two equilibrium points merge into one, $\sigma_\mp=\scr/2$, occurring when $\sigma_0=\scr$.}
    \label{fig:heatmap_solutions}
\end{figure*}

Figure~\ref{fig:heatmap_solutions} shows the dependence of $\sigma_-$ (left panel) and $\sigma_+$ (right panel), on the main model parameters, $\mb$ and $\ml$, for an initial magnetization $\sigma_0=10^8$. 
The lower branch $\sigma_-$ can generally achieve values substantially lower than $\sigma_0$, ranging from $\sim\scr/4$ to $\sigma_0/2$,
indicating substantial pair production and a corresponding reduction in magnetization. In contrast, the upper branch, $\sigma_+$, remains close to $\sigma_0$ throughout most of the parameter space. The lower-left portions of the plots corresponds to regions where primary pairs are  not in the fast-cooling regime and are therefore excluded from our analysis. A substantial fraction of the parameter space is also excluded by the condition $\sigma_0<\scr$, as indicated by the white regions above the solid line. In this regime, the supra-threshold solutions considered here cease to exist, and the system must instead be described using the near-threshold approximation. Overall, there is a restricted range of magnetic field and layer sizes that permits supra-threshold equilibrium solutions.  Among these, the lower branch, $\sigma_-$, corresponds to solutions with significant pair production and, consequently, substantial magnetization reduction.

\subsubsection{Near-threshold equilibrium}
We examine next the near-threshold equilibrium where the stationary magnetization is, by definition, expected to be close to the threshold magnetization.
Thus, we may write $\bar\sigma\approx\thr(1+\varepsilon)$, where $\varepsilon$ is used to quantify the deviation from the threshold value. The equations describing the steady state are
\begin{align} 
\label{eq:thr_prim}
    &\bar{n}_{\rm prim}=\frac{3 \frec}{\left(\kappa \bar\sigma\right)^2}, \\ \label{eq:thr_gamma}
    &\bar{n}_{\rm\gamma}=\frac{4\lB}{3b}\bar{n}_{\rm prim}-\frac{\bar{n}_{\rm sec}}{2},\\ 
    \label{eq:thr_beta}
    &\bar\beta=\frac{3}{2}\left(\frac{\thr}{\bar\sigma}\right)^2\frac{\bar{n}_{\rm sec}}{\bar{n}_{\gamma}^2}=\frac{1}{2}\left[1+\tanh{\left(q\left(\frac{\bar\sigma}{\thr}-1\right)\right)}\right], \\ \label{eq:thr_sec}
    &\bar{n}_{\rm sec}=2\lB\left(\frac{1}{\bar\sigma}-\frac{1}{\sigma_0}\right).
\end{align}

By substituting $\bar\sigma=\thr\left(1+\varepsilon\right)$ and linearizing for small $|\varepsilon|\ll1$, we obtain an equation that can be solved for $\varepsilon$,
\begin{align} \label{eq:thr_epsilon}
    &\left[F_0^2+2F_0\left(F_3-2F_1\right)\varepsilon\right]\tanh{\left(q\varepsilon\right)} \\ \nonumber
    &+\left[2F_0\left(F_3-2F_1\right)+6\left(3F_3-2F_2\right)\right]\varepsilon=6\left(F_3-F_2\right)-F_0^2,
\end{align}
where $F_1=4\frec\lB/(b\kappa^2\thr^2)$, $F_2=\lB/\sigma_0$, $F_3=\lB/\thr$, and $F_0=F_1+F_2-F_3$. A complication in deriving an analytical solution for $\varepsilon$ arises from the fact that the argument of the hyperbolic tangent function, $q\varepsilon$, is not necessarily a small quantity. Consequently, we cannot expand the hyperbolic tangent and we have to solve the equation numerically. We find that for large enough values of $q\sim10^4$--$10^6$, the correction to the threshold behaves as $\varepsilon\propto1/q$. Therefore, for the calculation of the near-threshold equilibrium, we will adopt $\bar\sigma=\thr$ and use the correction term for the calculation of $\bar\beta$.

\subsubsection{Equilibrium magnetizations and pair multiplicity}
We obtained three different solutions of the stationary pair--photon system, which correspond to three equilibrium magnetizations. The threshold equilibrium, $\bar\sigma=\thr$, corresponds to a state where the synchrotron photons can barely satisfy the condition for pair creation. The other two solutions, $\bar\sigma=\sigma_{\mp}$, manifest only if the initial magnetization is $\sigma_0\geq\scr$. The lower branch, denoted with the ``$-$'' subscript, is a state where although secondary pair production is high, effectively lowering the magnetization, the system manages to balance the production rate with the escape rate of secondaries. Last but not least, we have the upper branch, denoted with the ``$+$'' subscript. Here, the system reaches an equilibrium state with negligible pair production, leading to $\sigma_+\simeq\sigma_0$.

For each equilibrium magnetization, we can define the corresponding pair multiplicity $\eta$ as
\begin{eqnarray}
\eta & = & \frac{\sigma_0}{\bar{\sigma}}-1 \approx
\left \{ 
\begin{tabular}{lc}
$\scr/(4 \sigma_0) \ll 1$, & $\bar{\sigma}=\sigma_+$ \\ \\
$4\sigma_0/\sigma_{0, c} -1 > 1$, & $\bar{\sigma}=\sigma_-$ \\ \\
$\sigma_{0,c}/\sigma_{\rm thr}-1 \gg 1$, & $\bar{\sigma}=\sigma_{\rm thr}$
\label{eq:multiplicities}
\end{tabular}
    \right.
\end{eqnarray}
where we assumed $\sigma_0 > \scr$ in the first two cases. For the near-threshold equilibrium, the pair multiplicity presented above corresponds to the maximal one, since we assumed that the system transitions from $\sigma_0 \lesssim \sigma_{0, c}$ to the threshold magnetization. The maximal pair multiplicity can also be expressed in terms of the magnetic field strength and the length of the reconnection layer after substituting Eq.~\eqref{eq:sigma0_c},
\begin{equation}
    \eta_{\rm \max} \approx6\times10^6 \, \mb^{-5/2}\ml^{-1}\left(\sqrt{1+0.06\mb^2\ml}-1\right)^2-1.
    \label{eq:etamax}
\end{equation}

So far, we have treated all equilibrium solutions on equal footing. To assess their dynamical relevance, we perform next a linear stability analysis around each equilibrium point. Classifying solutions according to their stability provides insight into the equilibrium state of the system for different initial conditions.

\subsection{Linear Perturbation Analysis} \label{sec:linear_analysis}
If the initial magnetization of the system is $\sigma_0 > \thr$, it is expected to reach an equilibrium point with a magnetization $\bar\sigma$ equal to $\sigma_-$, $\sigma_+$, or $\thr$ due to the production of secondary pairs. 

Here, we investigate the stability of the 
supra-threshold and near-threshold equilibria\footnote{The trivial stationary solution obtained for $\sigma_0 < \thr$ is a stable fixed point.}. We perturb the system around the stationary solution by adding small perturbations, denoted with primed symbols
\begin{align}
\label{eq:pert1}
    &n_{\rm prim}=\bar{n}_{\rm prim}+n_{\rm prim}',  \\
    &n_{\gamma}=\bar{n}_{\gamma}+n_{\gamma}',  \\
    &\nsec=\bar{n}_{\rm sec}+\nsec', \\
    &\sigma=\bar{\sigma}+\sigma'.
    \label{eq:pert4}
\end{align}
We linearize our ODEs (Eqs.~\eqref{eq:ODEs1}--\eqref{eq:ODEs3}) by keeping up to first-order perturbative terms. We then write the 3-by-3 linearized system of equations in matrix form as
\begin{equation}
    \dot{X}=\mathcal{A}X,
\end{equation}
where the vector is defined as $X=(n_{\rm prim}',~\nph',~\nsec')^T$. The eigenvalue equation of the matrix $\mathcal{A}$ is $\mathcal{A}X=\lambda X(=\dot{X})$. For non-trivial solutions, the determinant ${\rm det}(\lambda\mathcal{I}-\mathcal{A})$ must be equal to zero. This leads to a polynomial equation for $\lambda$ whose roots are the eigenvalues of the system. 

The matrix of the supra-threshold equilibrium reads
\begin{equation}
    \mathcal{A}_{\rm sthr}=
    \begin{pmatrix}
    -\syn & 0 & 4\frec \kappa^{-1}\\
\frac{4\lB}{3b} & -1-\frac{2\bar{n}_{\gamma}}{3}\left(\frac{\bar\sigma}{\thr}\right)^2  & \frac{\bar{n}_{\gamma}}{3}\left(\frac{\bar\sigma}{\thr}\right)^2\frac{\bar{n}_{\gamma}\bar\sigma}{\lB}\\
     0 & \frac{4\bar{n}_{\gamma}}{3}\left(\frac{\bar\sigma}{\thr}\right)^2 & -1-\frac{2\bar{n}_{\gamma}}{3}\left(\frac{\bar\sigma}{\thr}\right)^2\frac{\bar{n}_{\gamma}\bar\sigma}{\lB}\\
   \end{pmatrix},
\end{equation}
where $\syn=4 \lB \kappa\bar{\sigma}/3 \gg 1$ is the synchrotron rate at equilibrium, and the characteristic polynomial is
\begin{align}
    \lambda^3&+\left(\syn+2+\frac{2\bar{n}_{\gamma}}{3}\left(\frac{\bar\sigma}{\thr}\right)^2 +\frac{\scr}{2\bar\sigma}\right)\lambda^2 \nonumber \\ 
    \label{eq:poly-1}
    &+\left[2\syn+1+(\syn+1)\left(\frac{2\bar{n}_{\gamma}}{3}\left(\frac{\bar\sigma}{\thr}\right)^2 +\frac{\scr}{2\bar\sigma}\right)\right]\lambda \\ 
    &+\syn\left(1+\frac{2\bar{n}_{\gamma}}{3}\left(\frac{\bar\sigma}{\thr}\right)^2 +\frac{\scr}{2\bar\sigma}\right)-\frac{64}{9}\frac{\frec\lB}{\kappa b}\bar{n}_{\gamma}\left(\frac{\bar\sigma}{\thr}\right)^2 =0. \nonumber
\end{align} 
The matrix of the near-threshold equilibrium is
\begin{equation}
    \mathcal{A}_{\rm nthr}=
    \begin{pmatrix}
    -\syn & 0 & 4\frec \kappa^{-1}\\
\frac{4\lB}{3b} & -1-\frac{2\bar{n}_{\gamma}}{3}\bar\beta & \frac{\thr\bar{n}_{\gamma}^2\bar\beta}{3\lB}\left(1+\frac{q}{2}\right)\\
     0 & \frac{4\bar{n}_{\gamma}}{3}\bar\beta & -1-\frac{2\thr\bar{n}_{\gamma}^2\bar\beta}{3\lB}\left(1+\frac{q}{2}\right)\\
   \end{pmatrix}
\end{equation}
and the corresponding characteristic polynomial is
\begin{align}
    \lambda^3&+\left(\syn+2+\frac{2\bar{n}_{\gamma}}{3}\bar\beta + \frac{2\thr\bar{n}_{\gamma}^2\bar\beta}{3\lB}\left(1+\frac{q}{2}\right)\right)\lambda^2  \nonumber\\
        \label{eq:poly-2}
    &+\left[2\syn+1+(\syn+1)\left(\frac{2\bar{n}_{\gamma}}{3}\bar\beta +\frac{2\thr\bar{n}_{\gamma}^2\bar\beta}{3\lB}\left(1+\frac{q}{2}\right)\right)\right]\lambda \\ 
    &+\syn\left(1+\frac{2\bar{n}_{\gamma}}{3}\bar\beta +\frac{2\thr\bar{n}_{\gamma}^2\bar\beta}{3\lB}\left(1+\frac{q}{2}\right)\right) - \frac{64}{9}\frac{\frec\lB}{b\kappa}\bar{n}_{\gamma}\bar\beta = 0.\nonumber
\end{align}

\begin{figure*}
    \centering
    \includegraphics[width=1\linewidth]{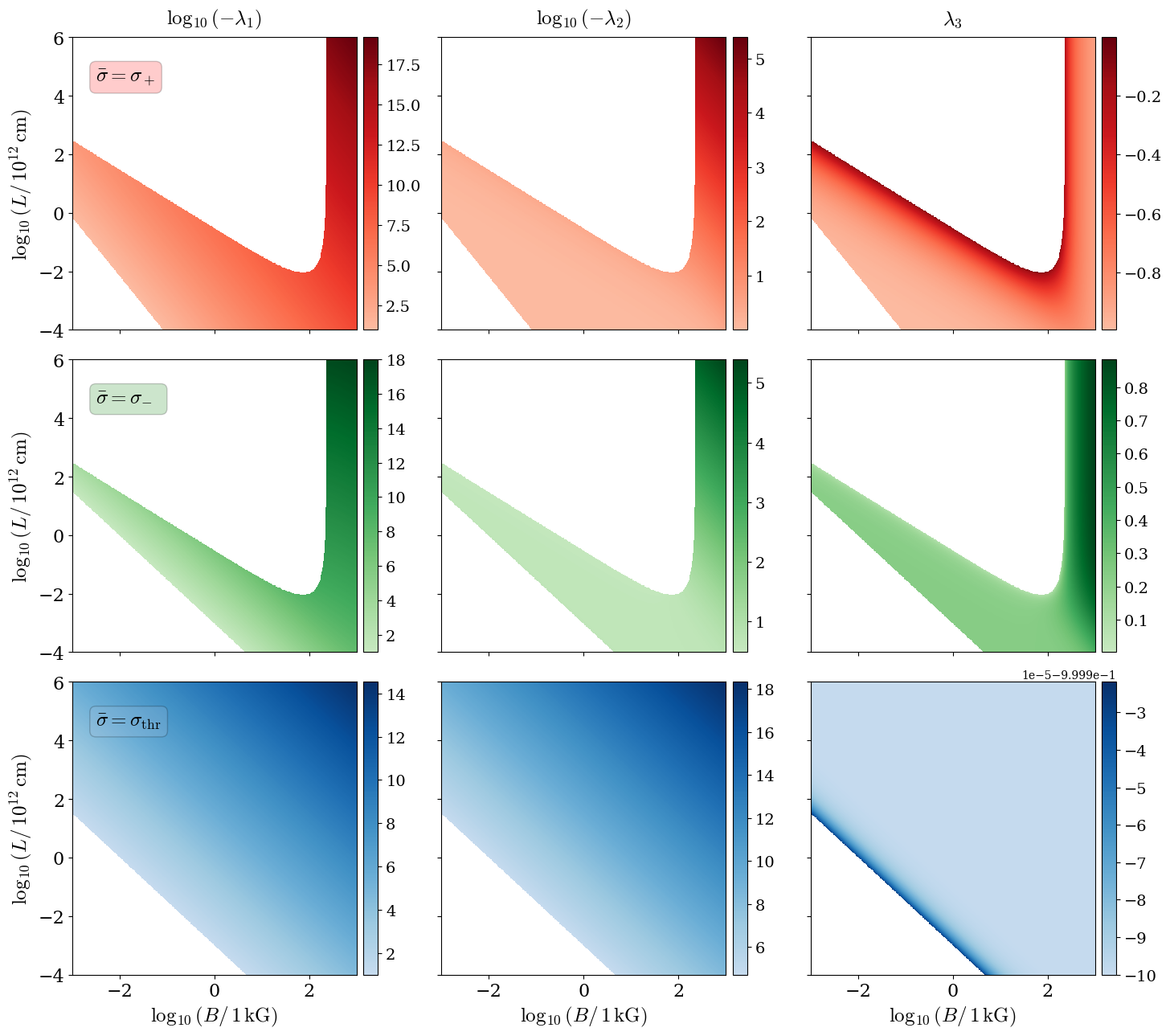} 
    \caption{Eigenvalues of the three stationary equilibria, $\sigma_+$ (top row, red), $\sigma_-$ (middle row, green), and $\thr$ (bottom row, blue), as functions of the magnetic field strength $B$ and current sheet length $L$, for an initial magnetization of $\sigma_0=10^8$. The first and second columns show $\log_{10}\left(-\lambda_1\right)$ and $\log_{10}\left(-\lambda_2\right)$, respectively, while the third column shows $\lambda_3$ on a linear scale. The logarithmic scale used for the first two eigenvalues highlights their magnitude across the parameter space, whereas a linear scale is used for the third eigenvalue to better represent its range of values while preserving its sign.}
    \label{fig:eigenvalues_heatmaps}
\end{figure*}

The eigenvalues are obtained after solving numerically Eqs.~\eqref{eq:poly-1} and \eqref{eq:poly-2} for the two cases, with the results presented in Fig.~\ref{fig:eigenvalues_heatmaps}. Each row corresponds to a different stationary solution, namely $\sigma_+$, $\sigma_-$, and $\thr$. All three eigenvalues associated with $\sigma_+$ and $\thr$ are negative across the parameter space, identifying them as stable fixed points. However, $\sigma_-$ has one positive and two negative eigenvalues, which classifies it as a saddle point. The inverses of the eigenvalues define characteristic timescales in units of $L/c$. In general, $\lambda_{1,2}^{-1}$ are orders of magnitude shorter than the advection timescale, indicating that perturbations away from the stationary states evolve on timescales that are effectively instantaneous compared with advection.

Although both $\thr$ and $\sigma_+$ are stable, we expect the system to settle at $\sigma_+$ whenever this solution exists. This expectation is motivated by the fact that, starting from an initially particle-free state, pair production increases the secondary pair density, thereby reducing the magnetization from its initial value. Given the ordering $\sigma_0>\sigma_+>\sigma_->\thr$, the system is expected to evolve towards $\sigma_+$, which is the first stable solution encountered along this evolution. This expectation is also supported by the numerical results presented in Sec.~\ref{sec:results}. By contrast, for $\sigma_0<\scr$, the threshold $\thr$ is the only solution, and we therefore expect the system to evolve from $\sigma_0$ toward $\thr$. Our main findings about the equilibrium points of the system are summarized in Table~\ref{tab1}.

\begin{table*}
\caption{Equilibrium magnetizations of the pair--photon system.}
\label{tab1} 
\centering
\begin{tabular}{ccccc }
 Symbol    & Expression & Description  & Pair multiplicity & Stability \\
 \hline
 $\sigma_{\rm thr}$    &  Eq.~\eqref{eq:sigma_thr}  & Near-threshold solution & $\eta \gg 1$ & Stable \\ 
 $\sigma_{-}$ & Eq.~\eqref{eq:sigma_mp} & Supra-threshold solutions & $\eta > 1$ & Saddle \\ 
 $\sigma_{+}$ & Eq.~\eqref{eq:sigma_mp} & Supra-threshold solutions  & $\eta \ll 1$ & Stable \\
 \hline
\end{tabular}
\end{table*}

\section{Numerical Approach} \label{sec:Numerical_Results}
This section focuses on the numerical approach that we adopted for our investigation of this dynamical system. We outline the numerical integration method we adopted for the ODEs, and present the main numerical results that support our stability analysis.

\subsection{Setup}
We numerically integrate the ODEs governing the three-variable system. We consider initial conditions corresponding to the onset of the pair cycle, such that at $\tau_i=0$ we have $\nprim^{(0)}=0$, $\nph^{(0)}=0$, $\nsec^{(0)}=0$, and $\sigma^{(0)}=\sigma_0$\footnote{In appendix~\ref{sec:appendix_2} we present the system's response after perturbing each one of the equilibrium states.}. The main input parameters of the system are the magnetic field $B$, the current sheet length $L$, and the initial magnetization $\sigma_0$. Unless explicitly stated, the steepness parameter is set to $q=10^5$. The system is solved as described below.

First, we evaluate the magnetization using the current secondary pair density according to Eq.~\eqref{eq:ODEs4}. Second, we calculate the smoothed Heaviside-like profile using Eq.~\eqref{eq:beta_sigma} and the updated magnetization. Finally, we solve the ODE system 
\begin{align} 
    &\frac{{\rm d} \nprim}{{\rm d}\tau}=\frac{4 \frec \lB}{\kappa \sigma} -\frac{4}{3}\lB\kappa\sigma\nprim,  \\ 
    &\frac{{\rm d}\nph}{{\rm d}\tau}= \frac{4\lB}{3 b} \nprim-\nph-\frac{1}{3}\left(\frac{\sigma}{\thr}\right)^{2}\nph^2\beta(\sigma), \\     
    &\frac{{\rm d}\nsec}{{\rm d}\tau}=\frac{2}{3}\left(\frac{\sigma}{\thr}\right)^{2}\nph^2 \beta(\sigma)-\nsec.
\end{align}
These equations are numerically integrated using the backward differentiation formula solver implemented in \texttt{scipy.integrate.solve\_ivp}. This implicit, variable-order, multi-step method automatically adjusts the timestep and method order according to the specified absolute and relative error tolerances, which is ideal for stiff systems as the one considered here.

\subsection{Results}\label{sec:results}
As a representative example, we adopt a
magnetic field strength $B\simeq250$~G and a length of the current sheet $L\simeq3\times10^{12}~\rm cm$. For these parameters, the critical and threshold magnetizations are $\scr\simeq10^{8.4}$ and  $\thr \simeq 10^5$ respectively. To demonstrate the system's behavior for different $\sigma_0/\scr$ values, we vary $\sigma_0$ in the range $\sim10^{6.6}$--$10^{8.8}$.
In Fig.~\ref{fig:sigma_eta_numerical} we present the results of ten different runs. Additionally, in appendix~\ref{sec:appendix_2} we present the numerical integration of perturbed states around the equilibrium points.

Focusing first on the left panel, we observe that for the four runs where $\sigma_0>\scr$, the magnetization barely changes from its initial value. The equilibrium states in these cases are described by the upper branch supra-threshold stationary solution $\sigma_+$. The lower branch in these runs is $\sigma_{-}\sim7\times10^7$--$10^8$, corresponding roughly to $\eta\sim1$--$8$; however, the system does not settle at this branch. When the initial magnetization drops below the critical value, the system is driven to the stable equilibrium characterized by the threshold magnetization. This transition occurs on timescales $\sim2$--$30L/c$, depending on how close to $\scr$ the system's initial magnetization is.
The sharp decrease in magnetization, from $\sim 10^{8.4}$ to $\sim 10^5$, is accompanied by a substantial increase in the pair multiplicity, as shown in the right panel of Fig.~\ref{fig:sigma_eta_numerical}. 

This behavior is consistent with the predictions of the linear stability analysis presented in Sec.~\ref{sec:Dynamical_System_Analysis}: the system evolves toward a stable stationary solution, and when the supra-threshold equilibria cease to exist, it transitions to the threshold state. The critical magnetization $\scr$ therefore marks a \textit{saddle-node bifurcation} of the supra-threshold stationary solutions: as $\sigma_0$ approaches $\scr$ from above, the two roots, $\sigma_-$ and $\sigma_+$, merge, and for $\sigma_0<\scr$ no real supra-threshold equilibria exist --- see also Eq.~\eqref{eq:sigma_mp}. In this regime, the only remaining stationary solution is the stable threshold equilibrium state, $\thr$.

\begin{figure*}
\centering
\includegraphics[width = 0.85\textwidth]{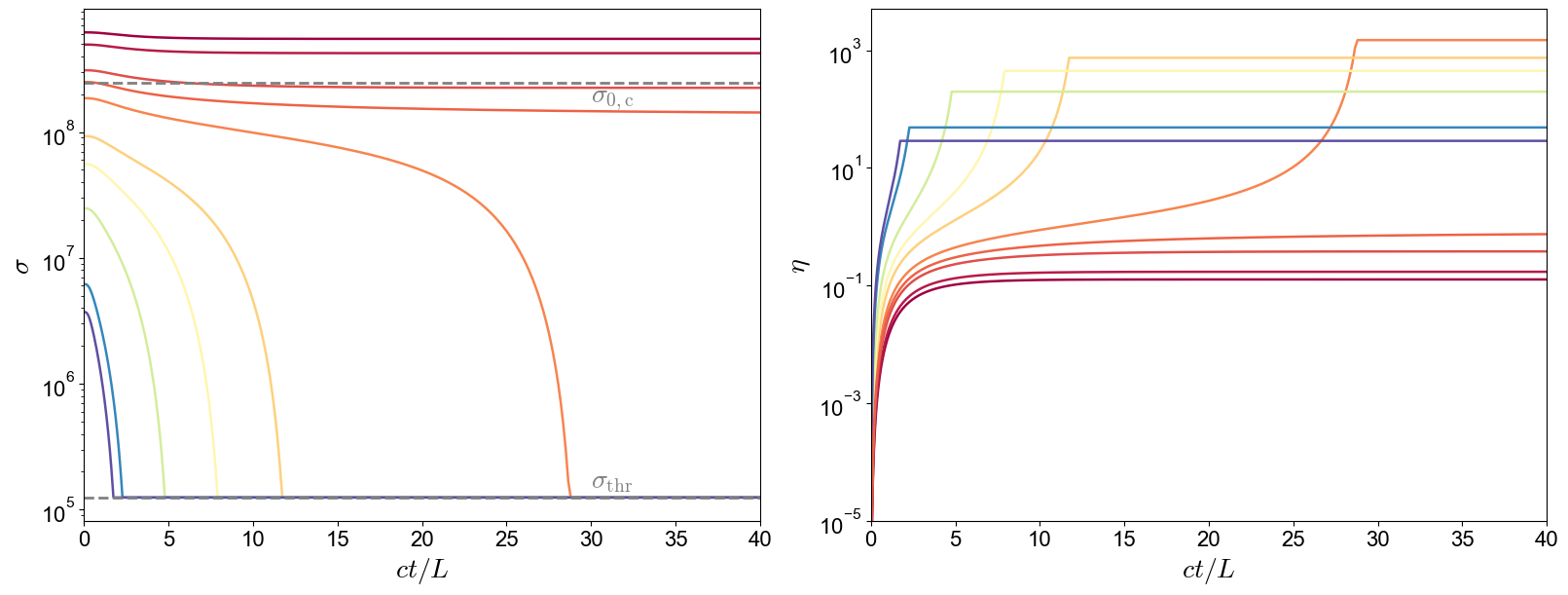}
\caption{Temporal evolution of plasma magnetization (left) and pair multiplicity (right) in a system with 
% characteristics similar to those found in Sagittarius A* 
 $L\simeq3\times10^{12}~\rm cm$ and $B\simeq250~\rm G$. Colored curves show results obtained for different initial magnetizations.}
\label{fig:sigma_eta_numerical}
\end{figure*}

\section{Astrophysical applications}\label{sec:astro} 

In this section, we explore the implications of our results for several astrophysical systems in which relativistic magnetic reconnection is expected to occur. These include the current sheet extending beyond the light cylinder of the Crab pulsar, the equatorial magnetospheric current sheets surrounding the supermassive black hole M87*, and those associated with the stellar-mass black hole Cyg~X-1. The characteristic magnetic field strength, current-sheet size, and initial plasma magnetization adopted for each system are summarized in Table~\ref{tab:astro}. We also report the corresponding critical and threshold magnetizations, together with the maximum pair multiplicity.

Before considering individual astrophysical sources, we briefly discuss the conditions under which our results apply. We assume that the accelerated particle distribution develops a hard power law with slope $-1$, extending up to a maximum Lorentz factor $\Gamma_{\max}\sim\kappa\sigma$. Since most of the particle energy is then carried by particles near the upper cutoff, we approximate the distribution by a monoenergetic population with characteristic Lorentz factor $\Gamma\sim\kappa\sigma$. This approximation may be affected by synchrotron radiative losses, which can modify the particle spectrum at the highest energies. A useful reference scale is the synchrotron radiation-reaction Lorentz factor,
\begin{equation}
\rad =
\left(\frac{6\pi e\beta_{\rm rec}}{\sigma_T B}\right)^{1/2}
\simeq 10^6\,\mathcal{B}^{-1/2},
\end{equation}
obtained by balancing the acceleration rate associated with the reconnection electric field, $E_{\rm rec}\sim\beta_{\rm rec}B$, against synchrotron losses in a magnetic field of strength $B$. Here, $\beta_{\rm rec}\sim0.1$ is the reconnection rate. We note that $\rad$ does not necessarily represent a strict upper limit on particle energies, since particles can be accelerated in X-points, where the magnetic field is strongly depleted, and subsequently cool inside plasmoids \citep[e.g.,][]{Hakobyan2019}. Nevertheless, radiative losses can soften the high-energy particle distribution, particularly when $\Gamma_{\max}\gtrsim\rad$ \citep[see also][]{Chen2023, Hakobyan_2023}. We therefore use $\rad$ as a characteristic scale to assess the potential importance of radiative cooling in the astrophysical systems considered below.

Setting $\sigma_0 = \rad$ into  Eq.~\eqref{eq:multiplicities}, one can derive a conservative estimate for the pair multiplicity, 
\begin{equation}
    \eta_{\rm rad} = \left( \frac{6 \pi \kappa^2 e \beta_{\rm rec} }{2^{1/2} \sigma_T B_{\rm cr}} \right)^{1/2} \approx  19
    \label{eq:eta_rad}
\end{equation}
which is independent of the astrophysical source parameters. 

We consider the Crab pulsar as a representative example of the pulsar population. We focus on the current sheet forming beyond its light cylinder, whose radius is $R_{\rm LC} = c P/(2\pi) \simeq 10^{8.2}~{\rm cm} \,  (P/33~{\rm ms})$, and set $L=R_{\rm LC}$. The dipole magnetic field at this distance is estimated to be $B_{\rm LC} \simeq 4\times 10^6$ G~\citep{US14}. 
The initial magnetization, prior to local pair enrichment from photon--photon pair creation in the reconnection, is given by $\sigma_0 = B_{\rm LC}^2/(4\pi \eta_{\rm pc} n_{\rm GJ} m_{\rm e} c^2)$, where $n_{\rm GJ} \approx B_{\rm LC}/(ecP) \approx 10^{6.9}~{\rm cm^{-3}} (B_{\rm LC}/10^{6.6}~{\rm G)}(P/33~{\rm ms})^{-1}$ is the Goldreich--Julian number density at the light cylinder, and $\eta_{\rm pc} \sim 10^5$ is the pair multiplicity supplied by the primary cascade in the polar-cap region  \citep[e.g.,][]{Timokhin_2015, Timokhin_2019}. 
For these parameters, we obtain an initial magnetization $\sigma_0\simeq10^{6.3}$, below the critical value $\scr\simeq10^{6.7}$. According to our stability analysis, the system will settle into the stable threshold equilibrium with $\thr \simeq 10^3$. The corresponding pair multiplicity is substantially larger than the radiation-reaction benchmark $\eta_{\rm rad} \approx 19$, which provides a reference for assessing the potential importance of radiative losses. Our results are broadly consistent with the plasmoid-averaged pair multiplicities found in PIC simulations of relativistic reconnection with photon--photon pair creation and radiative cooling \citep[see, e.g., Fig.~7 in][]{Hakobyan2019}.

M87 is a nearby ($d=16.8$~Mpc) elliptical galaxy hosting a central black hole with mass $M \simeq 6.5\times 10^9 M_{\odot}$ \citep{2019ApJ...875L...6E}.
We consider a current layer that forms in the magnetospheric region of the accreting black hole that has a length of $L \sim 5 R_g \simeq 10^{15.7}~\rm cm$ \citep[e.g.,][]{ripperda_black_2022, 2026MNRAS.552g1631C}, where $R_g=GM/c^2$ is the gravitational radius. 
We assume that the accretion flow around M87* is described by the magnetically arrested disk (MAD) model, consistent with modeling of the emission from the innermost accretion flow by the EHT Collaboration \citep{2021ApJ...910L..13E}. 
 The magnetic field strength at the black-hole horizon can then be estimated as $B_{\rm MAD} \simeq 200~{\rm G} \, \dot{m}_{-5}^{1/2} M_{9.7}^{-1/2} \eta_{\rm c-1}^{-1/2}$, where $\dot{m}$ is the mass accretion rate normalized to the Eddington rate $\dot{M}_{\rm Edd}$, and $\eta_{c}$ is the radiative efficiency defined as $L_{\rm Edd}/(M_{\rm Edd}c^2)$ \citep[see][]{SPSG2024}. However, EHT modeling yields field strengths of $\sim10$--$30$ G for accretion rates comparable to the one adopted here. We therefore take $B=30$ G as a representative value for the reconnecting magnetic field, noting that our conclusions are not expected to change significantly if the larger value $B_{\rm MAD}$ is adopted. 
 
 The initial plasma magnetization is considerably more uncertain. An upper limit can be estimated by assuming that the plasma density near the black-hole horizon is equal to the Goldreich--Julian density,
$n_{\rm GJ} \approx \Omega B_{\rm MAD}/(2\pi e c) \simeq 10^{-4.4}~{\rm cm}$, where $ \Omega \approx c/(2 R_g)$ \citep{Hakobyan2023}. This gives a maximum initial magnetization of $\sigma_{0,\rm GJ}\sim10^{14}$ if the reconnecting field is taken to be $B_{\rm MAD}$. In practice, the initial magnetization may be substantially smaller, since plasma can be supplied to the current sheet from the accretion disk through the dynamically evolving MAD environment, and/or through $\gamma\gamma$ pair creation \citep{Mo_cibrodzka_2011}. Given the extremely high value of critical magnetization, $\scr \simeq 10^{10.6}$, the system is likely to settle in the stable threshold equilibrium state characterized by $\thr\sim 10^{5.5}$. In particular, if $\sigma_0 \sim \rad \simeq 10^{6.8}$, the pair multiplicity will be given by $\eta_{\rm rad} \sim 19$.  

Cyg X-1 is a galactic X-ray binary system hosting a black hole at a distance $d \simeq 2$~kpc \citep{1999MNRAS.309..496G}. The inferred black-hole mass ranges from $\sim 9.5\,  M_\odot$ \citep{Paczynski_1974} to $\sim 21 \, M_{\odot}$ \citep{MillerJones_2021}, with more recent estimates in the range $13-18 \, M_\odot$ \citep{Ramachandran_2025}. Hereafter, we adopt $M = 15 \, M_\odot$ and a current layer of length $L = 2 R_g \simeq 10^{6.4}~\rm cm$. To estimate the magnetic field strength we assume that the magnetic pressure in the corona is comparable to the pressure in the accretion disk, with luminosity $L_{\rm acc}$ \citep[see Eq.~7 in][]{Beloborodov2017}: $B \simeq 10^{7.7} \, \text{G} \, \left(L_{\rm acc}/(10^{37.5}~{\rm erg \, s^{-1}})\right)^{1/2}\left( M/(15 M_\odot) \right)^{-1/2}$. The combination of very strong magnetic fields with small system sizes leads to much lower critical magnetization with respect to the other systems, $\scr \simeq 10^{5.6}$. If $\sigma_0 \sim \rad \ll \scr$, the system will be driven to the threshold equilibrium state with $\thr \sim 300$.

\begin{table}
\caption{Typical parameters of reconnection layers in astrophysical sources.}
\label{tab:astro} 
\centering
\begin{tabular}{cccc}
\hline
    & Crab & M87* &  Cyg X-1  \vspace{0.03in} \\
\hline
$B$ (G) &   $10^{6.6}$  & $10^{1.5}$ & $10^{7.7}$ \\
$L$ (cm) &  $10^{8.2}$ & $10^{15.7}$ & $10^{6.4}$\\
% $\sigma_0$ & $10^{6.3}$ &  $< 10^{14}$  \\
\hline
$\rad$ & $10^{4.3}$ &  $10^{6.8}$ & $10^{3.7}$ \\
$\scr$ & $10^{6.7}$ & $10^{10.7}$ & $10^{5.6}$\\
$\thr$ & $10^3$ & $10^{5.5}$ & $10^{2.4}$\\
$\eta_{\max}$ & $10^{3.7}$ & $10^{5.1}$ & $10^{3.2}$\\
$\eta_{\rm rad}$ & \multicolumn{3}{c}{$10^{1.3}$}  \\
\hline
\end{tabular}
\end{table}

\section{Discussion and Conclusions} \label{sec:Discussion_and_Conclusions}
In this work, we investigated the regulation of the upstream magnetization through photon--photon pair production in magnetic reconnection layers. Using a simplified monoenergetic description of the coupled evolution of primary pairs, photons, and secondary pairs, we derived the stationary solutions of the system and examined their stability. Our analysis revealed the existence of three equilibrium magnetizations: two supra-threshold solutions, $\sigma_-$ and $\sigma_+$, and one near-threshold solution, $\thr$. Linear stability analysis showed that $\sigma_+$ and $\thr$ are stable, whereas $\sigma_-$ is a saddle point.

An important outcome of this study is the existence of a critical magnetization, $\scr$, which determines the long-term evolution of the system. For $\sigma_0>\scr$, the system admits the supra-threshold solutions $\sigma_\mp$, whereas for $\sigma_0<\scr$ these solutions cease to exist and the only remaining equilibrium is $\thr$. Therefore, $\scr$ marks a saddle-node bifurcation.
Our numerical integrations consistently evolve toward the stable solution $\sigma_+$ whenever it exists, while systems with $\sigma_0<\scr$ evolve toward the near-threshold state. The critical magnetization therefore separates two distinct evolutionary regimes: one in which the magnetization remains close to its initial value, and another in which pair loading is significant and the system reaches the threshold.

Furthermore, the critical magnetization allows us to define a maximal attainable pair multiplicity for a system characterized by a magnetic field strength $B$ and current-sheet length $L$. The largest pair enrichment is achieved when $\sigma_0\simeq\scr$, allowing the system to evolve toward the near-threshold equilibrium. For lower values of $\sigma_0$, the separation between the initial and threshold magnetizations decreases, reducing the resulting pair multiplicity. Therefore, $\scr$ quantifies the maximum pair loading that can be sustained by a reconnection layer. This estimate, however, is applicable only when radiative losses do not significantly modify the particle distribution, which requires $\sigma_0\lesssim\rad$. For $\sigma_0\gg\rad$, radiative cooling is expected to modify the high-energy particle spectrum, potentially invalidating the assumptions underlying our analysis. In this regime, the maximum multiplicity predicted by our model should be regarded as a true upper limit, while $\eta_{\rm rad} = \rad/\sigma_{\rm thr}\approx19$, provides a conservative lower estimate. Interestingly, this radiation-reaction benchmark is independent of the macroscopic parameters of the system and is significantly smaller than the maximal multiplicities predicted by our model.

Our near-threshold solution is in good agreement with the low-magnetization equilibrium identified by \cite{Chen2023}. In particular, both solutions exhibit the same dependence on the magnetic field ($B^{-1/2}$) and have comparable values. This agreement supports the interpretation of $\thr$ as a self-regulated equilibrium state, in which pair loading reduces magnetization until the pair-production rate becomes sufficiently suppressed to balance the escape of secondary pairs. We note, however, that Eq.~20 of \cite{Chen2023}, whose roots determine the effective magnetization, does not account for the contribution of primary pairs to the plasma density. This omission becomes important when secondary pair production is inefficient, since the effective magnetization in their treatment is determined solely by the density of pairs produced through $\gamma\gamma$ interactions. Including the primary-pair contribution, the magnetization can instead be written as $\sigma\simeq \sigma_0/(1+\sigma_0/\sigma_{\rm Chen})$, where $\sigma_{\rm Chen}$ is the expression on the right-hand side of their Eq.~20. Solving for the equilibria using this modified expression leads to two notable differences. First, an additional solution appears close to the initial magnetization, analogous to our higher-magnetization supra-threshold solution, $\sigma_+$. Second, the two high-magnetization solutions disappear below a critical initial magnetization, leaving only the near-threshold equilibrium, as in our analysis. Although the precise locations of these solutions and their dependence on the system parameters differ from our results, this qualitative correspondence suggests that our stability analysis may also be applicable to the equilibria described by \cite{Chen2023}.

Our model predicts that the magnetization in a current layer formed in the magnetospheric region of M87* reaches a steady state described by the equilibrium point, with $\thr\sim10^{5.5}$. This is consistent with the solution of Eq.~20 in \cite{Chen2023} under the same conditions, which gives $\sigma\sim10^{5.2}$. In contrast, \cite{SPSG2024} find substantially lower equilibrium magnetizations, as low as $\sim300$ for $\dot{m}=10^{-5}$, or $\sim3000$ for $\dot{m}=10^{-6}$. This difference may arise from the distinct treatment of particle populations in the two models. 

In particular, the model of \cite{SPSG2024} is motivated by three-dimensional particle-in-cell simulations of relativistic reconnection, which reveal two distinct particle populations. The first consists of ``free'' particles, with $\sigma\lesssim\Gamma\leq\rad$, which are accelerated by the reconnection electric field as they meander above and below the current layer. The second consists of ``trapped'' particles confined within magnetic flux tubes. This population includes particles that remain trapped in the current sheet after being accelerated at X-points (the ``X-trap'' population), reaching energies $\Gamma\sim\sigma$, as well as particles from the free population that become trapped at an energy-dependent rate \citep[see also][]{Zhang_2021, Zhang_2023}. The highest-energy synchrotron photons emitted by the free population, with characteristic particle energies approaching $\rad$, provide the main source of photons that produce secondary pairs. 
 
In our model, the primary pairs are analogous to the X-trap population in \cite{SPSG2024}. Their synchrotron emission reaches the pair-production threshold when the magnetization approaches $\sigma_{\rm thr}\sim10^{5.5}$. However, in the model of \cite{SPSG2024}, the free population can continue to produce more energetic synchrotron photons even when the magnetization reaches this value. These photons can sustain further secondary pair production and drive the magnetization to values below our predicted threshold. This qualitative difference may therefore explain the lower equilibrium magnetizations found by \cite{SPSG2024}: unlike in our model, their threshold magnetization does not constitute a strict lower limit on the equilibrium magnetization. Our analysis in light of the results of \cite{SPSG2024} points to the interesting conclusion that pair enrichment may be more effective in three-dimensional reconnection simulations.

The results presented here should be interpreted in light of the simplifying assumptions of the model. Most notably, all particle populations were treated as monoenergetic and the reconnection layer was represented as a system with fixed size and magnetic field strength without structural information or time variation. While these assumptions make the problem more tractable, they do not capture the full complexity of realistic reconnection environments. Inverse Compton scattering was also left out of this study. However, we found that the photon energy density is generally smaller than the magnetic field energy density, making synchrotron cooling the dominant loss term. Nevertheless, other simplifying assumptions of the model may have a more significant impact on the results. In particular, our comparison with the results of \cite{SPSG2024} suggests the intriguing possibility that pair enrichment may be more efficient in three-dimensional reconnection, owing to the additional contribution of the free particle population to secondary pair production. An important next step is to determine whether our supra-threshold equilibria persist in more realistic reconnection environments, and how the dimensionality of the system affects pair loading. This could be investigated with first-principle kinetic simulations that self-consistently capture the particle and photon distributions, as well as the spatial structure and time evolution of the reconnection layer.

\begin{acknowledgements}
F.B.\ acknowledges support from the FED-tWIN programme (profile Prf-2020-004, project ``ENERGY'') issued by BELSPO, and from the FWO Junior Research Project G020224N granted by the Research Foundation -- Flanders (FWO). The authors acknowledge that the present paper contains further developments and extensions of the MSc diploma thesis of the first author.
\end{acknowledgements}

\bibliographystyle{aa} % style aa.bst
\bibliography{paper.bib}

\clearpage
% \FloatBarrier
\appendix 
\section{Perturbed solutions} \label{sec:appendix_2}
\begin{figure*}
\centering
\includegraphics[width = 0.85\textwidth]{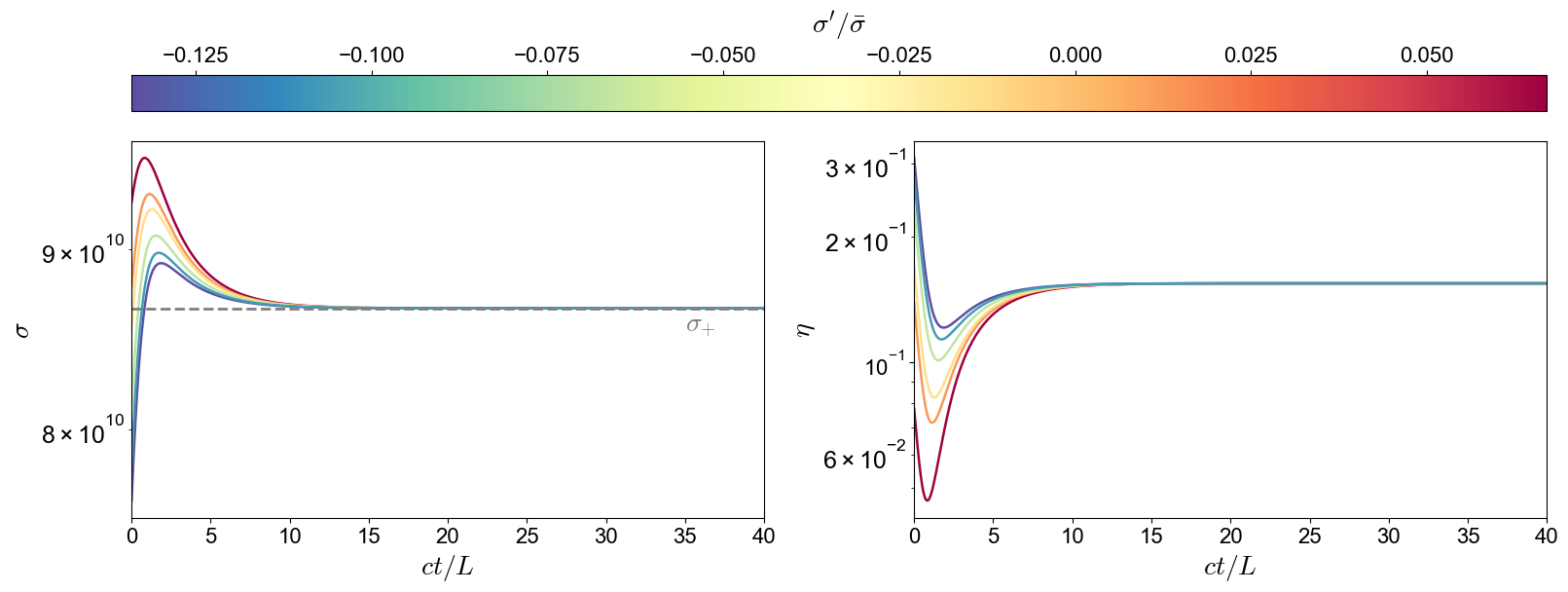}
\caption{Temporal evolution of plasma magnetization (left) and pair multiplicity (right) in a system perturbed around the upper supra-threshold solution, $\sigma_+$. The system size is set to $L\simeq10^{15.7}~\rm cm$, the magnetic field strength is $B\simeq10^{1.5}~\rm G$, and the upstream magnetization $\sigma_0=10^{11}$. Colored curves show results obtained for different perturbations $\sigma'/\bar\sigma$, where $\bar\sigma=\sigma_+$. The system returns to the stable equilibrium within a few advection timescales as expected from our eigenvalue analysis.}
\label{fig:sigma_+_perturbation}
\end{figure*}

\begin{figure*}
\centering
\includegraphics[width = 0.85\textwidth]{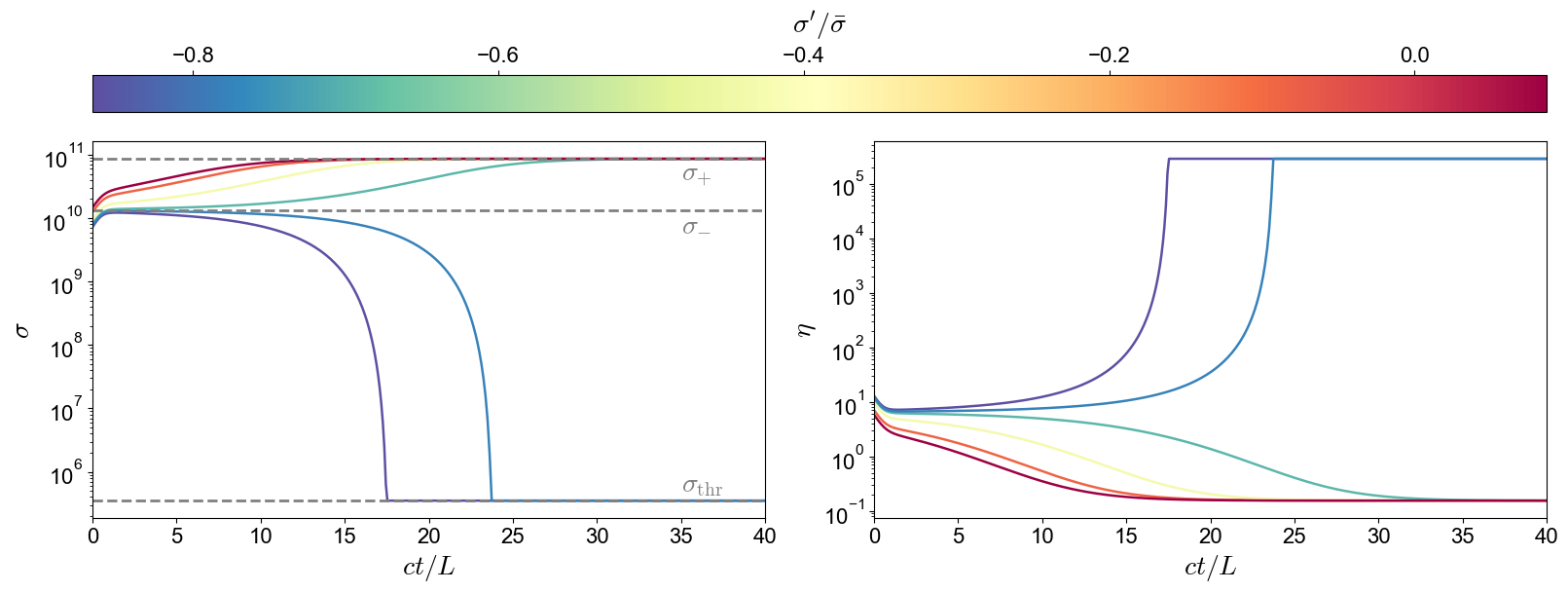}
\caption{Temporal evolution of plasma magnetization (left) and pair multiplicity (right) in a system perturbed around the lower supra-threshold solution, $\sigma_-$. The system size is set to $L\simeq10^{15.7}~\rm cm$, the magnetic field strength is $B\simeq10^{1.5}~\rm G$, and the upstream magnetization $\sigma_0=10^{11}$. Colored curves show results obtained for different perturbations $\sigma'/\bar\sigma$, where $\bar\sigma=\sigma_-$. The system either turns to the stable supra-threshold equilibrium, $\sigma_+$, or drops down to the threshold, demonstrating the saddle-point characterization of the $\sigma_-$ equilibrium.}
\label{fig:sigma_-_perturbation}
\end{figure*}

\begin{figure*}
\centering
\includegraphics[width = 0.85\textwidth]{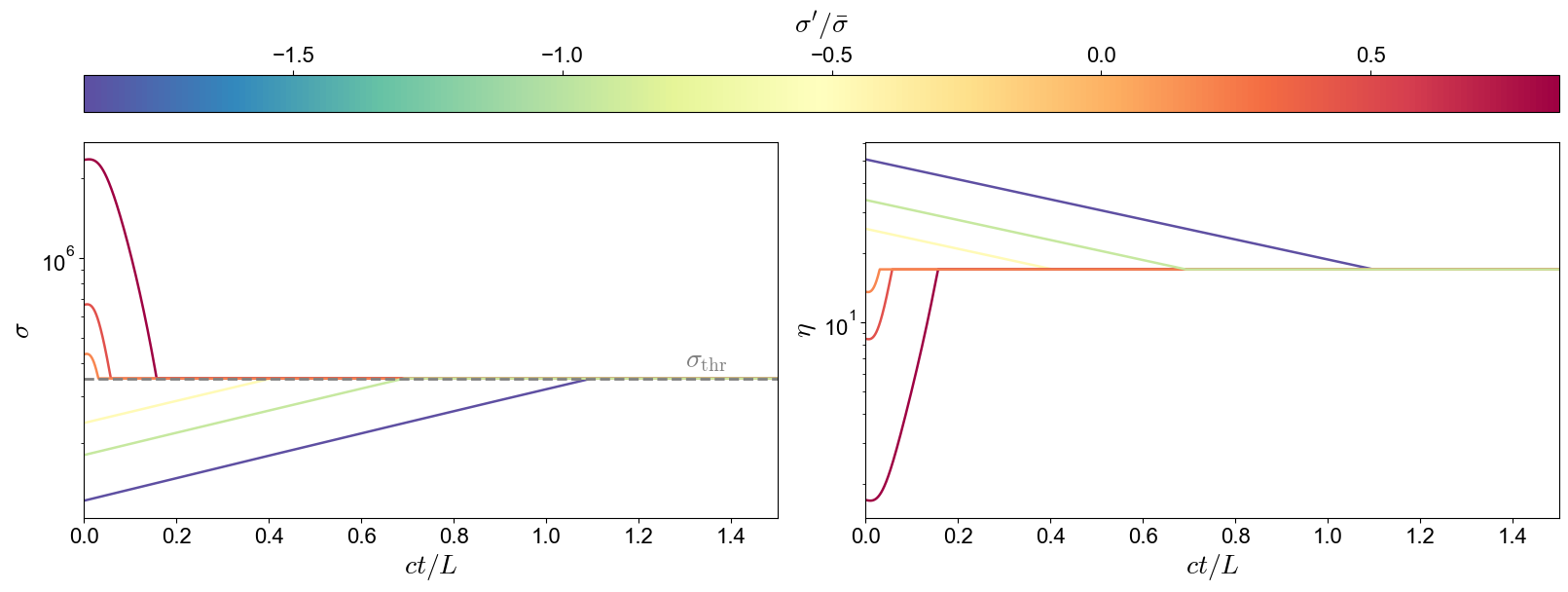}
\caption{Temporal evolution of plasma magnetization (left) and pair multiplicity (right) in a system perturbed around the near-threshold solution $\thr+$. The system size is set to $L\simeq10^{15.7}~\rm cm$, the magnetic field strength is $B\simeq10^{1.5}~\rm G$, and the upstream magnetization $\sigma_0=10^{5.8}$. Colored curves show results obtained for different perturbations $\sigma'/\bar\sigma$, where $\bar\sigma=\thr$. The system quickly returns to the stable equilibrium within less than one dynamical timescale.}
\label{fig:sigma_thr_perturbation}
\end{figure*}

We present numerical solutions of the temporal evolution of magnetization $\sigma$ and pair multiplicity $\eta$ after perturbing each one of the equilibrium states defined in Table~\ref{tab1}. The results are presented in Figs.~\ref{fig:sigma_+_perturbation} -- \ref{fig:sigma_thr_perturbation}. Our numerical solutions verify the results of the perturbative analysis presented in Sec.~\ref{sec:linear_analysis}.

\end{document}